\documentclass[journal,onecolumn]{IEEEtran}
\usepackage{amsmath,amssymb,amsfonts}
\usepackage{graphicx}
\usepackage{bm}
\usepackage[caption=false]{subfig}
\usepackage[ruled,vlined,linesnumbered]{algorithm2e}
\SetAlFnt{\footnotesize}\SetAlCapFnt{\footnotesize}\SetAlCapNameFnt{\footnotesize}
\newtheorem{lemma}{Lemma}
\newtheorem{proposition}{Proposition}
\newtheorem{remark}{Remark}
\newcommand{\Fb}{\mathbf{F}}
\newcommand{\Hb}{\mathbf{H}}
\newcommand{\Gb}{\mathbf{G}}
\newcommand{\ab}{\mathbf{a}}
\newcommand{\fb}{\mathbf{f}}
\newcommand{\hb}{\mathbf{h}}

\AtBeginDocument{
  \setlength{\abovedisplayskip}{3pt plus 1pt minus 1pt}
  \setlength{\belowdisplayskip}{3pt plus 1pt minus 1pt}
  \setlength{\abovedisplayshortskip}{1pt plus 1pt}
  \setlength{\belowdisplayshortskip}{3pt plus 1pt minus 1pt}
}
\makeatletter
\def\ps@IEEEtitlepagestyle{%
  \def\@oddhead{%
    \hbox to \textwidth{\hfil\normalfont\scriptsize\itshape
    This paper has been accepted for publication in IEEE Wireless Communications Letters. Copyright has been transferred to IEEE.\hfil}}%
  \let\@evenhead\@oddhead
  \let\@oddfoot\@empty
  \let\@evenfoot\@empty
}
\makeatother
\begin{document}
\title{Closed-Form Analog Beamforming via Geometric Assignment for Satellite-Formation Hybrid Arrays}
 \author{

\IEEEauthorblockN{Changhao He,
                  Xiaojuan Zhang,~\IEEEmembership{Senior Member,~IEEE,} Francois Chin Po Shin}
 \thanks{C. H. He is with King Abdullah University of Science and Technology, Saudi Arabia (changhao.he@kaust.edu.sa).
 X. J. Zhang and C. P. Shin are with A*STAR Institute of Advanced Intelligence and Computing (A*STAR IAIC), Singapore (xiaojuanzhang@ieee.org, Francois\_Chin@a-star.edu.sg).
 Corresponding author: X. J. Zhang. }
  \thanks{This work was supported by the Agency for Science, Technology and Research (A*STAR), Singapore under the Semiconductor RIE Flagship Programme (Integrated Circuit Design \& Systems), grant No. H26-MSE1535.}
}

\maketitle
\begin{abstract}
Satellite formations form sub-connected hybrid arrays, but successive-interference-cancellation (SIC) beamforming requires sequential eigenvalue updates and element-level channel state information (CSI). We propose geometry-based satellite--user assignment with closed-form spherical-wave conjugate-phase focusing. Under identical digital processing, the proposed design incurs at most a $0.31$\,dB average SNR-equivalent loss relative to SIC in the evaluated orbital line-of-sight scenario with at least two satellites per user. We explain this performance through port-domain conditioning, derive an exact rank-$r$ SIC reformulation with reduced complexity, and develop conditioning-aware assignment for full loading. Simulations further assess robustness to channel ageing, phase drift, panel errors, and inter-satellite-link control impairments.
\end{abstract}


\begin{IEEEkeywords}
Analog beamforming, closed-form beamforming, hybrid beamforming,
low-Earth-orbit (LEO) satellites, satellite formations,
satellite--user assignment.
\end{IEEEkeywords}

\section{Introduction}

\IEEEPARstart{S}{atellite} formations create large distributed apertures
for which fully digital beamforming is impractical because of payload,
power, and inter-satellite communication constraints. Hybrid
beamforming is natural: each satellite applies phase-only
analog beamforming over its local antenna array, while a centralized
processor coordinates one digital port per satellite through
inter-satellite links (ISLs)~\cite{he2024}. At the precoder level, this architecture has the same block-diagonal structure as a terrestrial sub-connected hybrid array
\cite{gao2016,hu2024,he2026}, under the correspondence \emph{subarray}
$\leftrightarrow$ \emph{satellite}, \emph{RF chain}
$\leftrightarrow$ \emph{satellite digital port}, and digital dimension
$M$ $\leftrightarrow$ \emph{number of satellites}.

A common analog design is successive interference cancellation (SIC), which sequentially selects beams through dominant-eigenvector computations~\cite{gao2016,hu2024}. These updates become costly for satellite formations with large local arrays and require element-level channel state information (CSI). Geometry-based focusing offers a simpler alternative: satellite--user assignment determines each satellite's target, and closed-form conjugate-phase beamforming follows from orbital geometry. The key question is whether this simpler analog design can approach SIC under identical digital processing.

Most analog beamforming designs optimize over element-level CSI,
including iterative analog-precoder optimization \cite{hu2024} and
SIC-based schemes for sub-connected architectures \cite{gao2016}. A
different line of work combines per-subarray phase matching with user
assignment. For a fixed sub-connected array,
\cite{zhao2024,zhao2024sp} assign one subarray to each user by
maximizing the sum of assigned gains, set each analog beam to the phase
of the dominant singular vector of the element-level channel, and treat
the effective channel as nearly diagonal, an approximation justified
asymptotically in \cite{zhao2024sp}. Cooperative satellite
architectures combine per-satellite beam alignment with digital
interference mitigation and heuristic satellite scheduling
\cite{zhang2024}, while formation-of-arrays architectures are studied
in \cite{degaudenzi2025}. It remains unclear when such designs can
approach SIC under the same digital stage in a satellite formation,
where users may lie within one panel footprint and the diagonal
approximation may be inaccurate.

This letter studies geometry-based satellite--user assignment with closed-form spherical-wave focusing. The main contributions are threefold:
(i) We compare the proposed analog design with ordered SIC under the same digital stage and derive an exact rank-$r$ SIC reformulation that reduces computational complexity without changing SIC decisions (Lemma~\ref{lem:rankr}).
(ii) We establish a non-asymptotic lower bound on the smallest port-domain singular value for independent random channels and phase-matched beams (Lemma~\ref{lem:cond}) and identify the distinct conditioning behavior of orbital line-of-sight clusters (Remark~\ref{rem:orb}).
(iii) We develop conditioning-aware assignment for full loading (Algorithm~\ref{alg:swap}) and evaluate sensitivity to phase drift and inter-satellite-link impairments.

\section{System Model and the SIC Baseline}\label{sec:model}
\begin{figure}[t]
\centering
\includegraphics[width=0.95\linewidth]{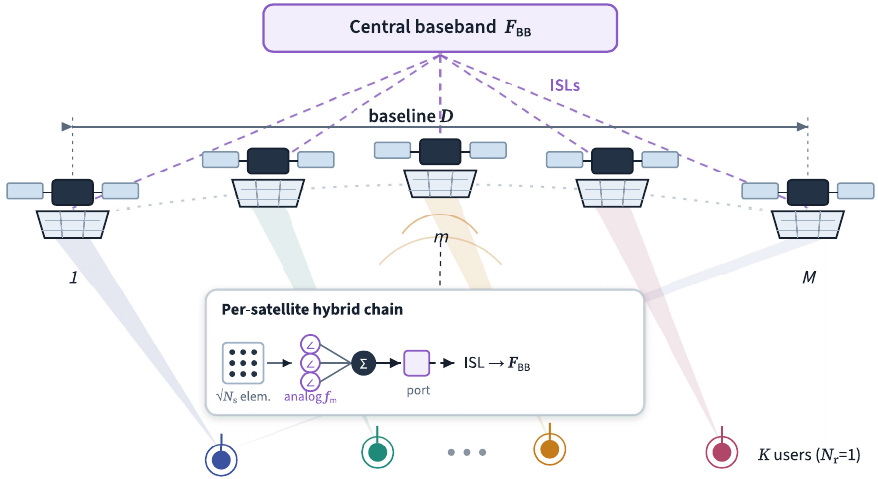}
\vspace{-4pt}
\caption{System model: $M$ LEO satellites, $N_s$-element panels, one
digital port each over ISLs.}
\label{fig:sys}
\end{figure}
\subsection{Formation channel and hybrid structure}
Consider $M$ LEO satellites spanning an arc baseline $D$
(Fig.~\ref{fig:sys}). Satellite $m$ carries an $N_s$-element
$\sqrt{N_s}\!\times\!\sqrt{N_s}$ planar array with $\lambda/2$
spacing, where $\lambda$ is the carrier wavelength. The formation
provides $N_t=MN_s$ antennas to serve $K$ single-antenna users
($N_r=1$).

Under free-space line-of-sight (LoS) propagation, the spherical-wave
channel from element $s$ of satellite $m$ at $\mathbf q_{m,s}$ to
user $k$ at $\mathbf p_k$ is
\begin{equation}\label{eq:chan}
h_{k,(m,s)}
=
\frac{\lambda}{4\pi r_{k,m,s}}
e^{-j\frac{2\pi}{\lambda}r_{k,m,s}},
\end{equation}
where
$r_{k,m,s}
=
\|\mathbf{p}_k-\mathbf{q}_{m,s}\|$ is the propagation range.

The transmitter uses the hybrid precoder
$\mathbf{F}_{\mathrm{RF}}\mathbf{F}_{\mathrm{BB}}$, where
$\mathbf{F}_{\mathrm{RF}}
=
\mathrm{blkdiag}(\mathbf{f}_1,\ldots,\mathbf{f}_M)$
is phase-only and block diagonal, with
$\mathbf{f}_m\in\mathbb{C}^{N_s\times1}$ and
$|[\mathbf{f}_m]_s|=1/\sqrt{N_s}$.
Let $\mathbf{h}_k\in\mathbb{C}^{N_t}$ stack the channel coefficients in
\eqref{eq:chan}, and $\Hb=[\hb_1,\ldots,\hb_K]^T$. User $k$ receives
\begin{equation}\label{eq:rx}
y_k
=
\mathbf{h}_k^{T}
\mathbf{F}_{\mathrm{RF}}
\mathbf{F}_{\mathrm{BB}}
\mathbf{s}
+n_k
=
\mathbf{g}_k^{T}
\mathbf{F}_{\mathrm{BB}}
\mathbf{s}
+n_k,
\end{equation}
where $\mathbf s$ contains the $K$ unit-power user symbols,
$n_k\sim\mathcal{CN}(0,\sigma_n^2)$, and the effective port-domain
channel is
\begin{equation}\label{eq:port}
\mathbf{G}
=
\mathbf{H}\mathbf{F}_{\mathrm{RF}}
\in
\mathbb{C}^{K\times M},
\qquad
\mathbf{G}
=
[\mathbf{g}_1,\ldots,\mathbf{g}_K]^T.
\end{equation}

The digital stage operates on the $M$ satellite ports. For $M\ge K$
and a full-row-rank effective channel $\mathbf G$, we apply block
diagonalization (BD)~\cite{spencer2004}. Let
$\widetilde{\mathbf{G}}_k$ denote $\mathbf G$ with row $k$ removed.
The precoder for user $k$ is
\begin{equation}\label{eq:bd}
\mathbf{f}_{\mathrm{BB},k}
=
\frac{\mathbf{P}_k^{\perp}\mathbf{g}_k^{*}}
{\|\mathbf{P}_k^{\perp}\mathbf{g}_k^{*}\|},
\qquad
\mathbf{P}_k^{\perp}
=
\mathbf{I}_M
-
\widetilde{\mathbf{G}}_k^{H}
(\widetilde{\mathbf{G}}_k\widetilde{\mathbf{G}}_k^{H})^{-1}
\widetilde{\mathbf{G}}_k .
\end{equation}

After water-filling \cite{jindal2005} with user powers $p_k$ and
$\mathrm{SNR}=\sum_k p_k/\sigma_n^2$, the achievable sum rate is
\begin{equation}\label{eq:sumrate}
R
=
\sum_{k=1}^{K}
\log_2
\!\left(
1+
\frac{
p_k
|\mathbf{g}_k^{T}\mathbf{f}_{\mathrm{BB},k}|^2
}{
\sigma_n^2
}
\right).
\end{equation}

All analog designs use the same BD and water-filling procedure,
recomputed for respective effective channels $\mathbf G$.

\emph{ISL model.}
A central processor (CP) estimates the effective channel $\Gb$ from port-domain pilots and computes the digital precoder $\Fb_{\mathrm{BB}}$. Each satellite computes its analog weights locally from geometry and receives either its $K$ digital coefficients and the user streams or its precoded port signal. In the coefficient-delivery mode, each refresh involves $KM$ channel coefficients and $KM$ digital-precoder coefficients; user-data traffic is accounted for separately. We assume ideal ISLs in the analytical model and examine quantization, delays, and packet losses in Sec.~\ref{sec:num}.

\vspace{-4pt}
\begin{table}[ht]
\caption{Analog-stage cost per update at the formation dimensions
($M{=}61$, $N_s{=}729$, $K{=}8$, $N_r{=}1$, $r{=}KN_r$; single-thread measurements).}
\vspace{-5pt}
\label{tab:cplx}
\centering
\footnotesize
\begin{tabular}{lccc}
\hline
Scheme & Kernel order & cMAC & wall-clock \\
\hline
SIC, dense \cite{hu2024} & $O(M^2N_s^2 K N_r)$ & $2{\times}10^{10}$ &
$\sim17.4$\,min \\
SIC, rank-$r$ & $O(MN_s r^{2}{+}M^{2}r^{3})$ &
$4{\times}10^{6}$ & $0.12$\,s \\
Conj.\ phase & $O(MN_s)$ & $4{\times}10^{4}$ &
closed form \\
\hline
\end{tabular}
\end{table}
\vspace{-6pt}



\subsection{The SIC analog stage and its cost}

The SIC-based analog beamformer in \cite{hu2024} constructs
$\mathbf{F}_{\mathrm{RF}}$ sequentially. At each stage, it selects
the remaining satellite with the largest dominant eigenvalue:
\begin{equation}\label{eq:sic}
m^{\star}
=
\arg\max_m
\lambda_{\max}(\bm{\Gamma}_m),
\qquad
\bm{\Gamma}_m
=
\Hb_m^H\mathbf S^{-1}\Hb_m ,
\end{equation}
where the maximization is over the remaining satellites,
$\Hb_m$ is the channel block of satellite $m$, and $\mathbf S$ is
the SIC whitening matrix. The corresponding phase-only beam is
$\ab^\star=N_s^{-1/2}e^{j\angle\mathbf v_1}$, where $\mathbf v_1$
is a principal eigenvector of $\bm{\Gamma}_{m^\star}$. The inverse
covariance is then updated as
\begin{equation}\label{eq:sm}
\mathbf S^{-1}
\leftarrow
\mathbf S^{-1}
-
c\,
\frac{
\mathbf S^{-1}\hb\hb^H\mathbf S^{-1}
}{
1+c\,\hb^H\mathbf S^{-1}\hb
},
\qquad
\hb=\Hb_{m^\star}\ab^\star ,
\end{equation}
where $c=\mathrm{SNR}/K$. Under capacity ordering, the dominant cost is
$C_{\mathrm{SIC}}\approx\tfrac{M^2}{2}N_s^2(KN_r+t)$ cMAC/update,
where $t$ is the number of power-iteration steps. This amounts to
tens of billions of cMACs at the tested formation dimensions
(Table~\ref{tab:cplx}). SIC also requires element-level CSI $\Hb$
and remains sequential because of the covariance updates.

\section{Proposed Closed-Form Analog Stage}
\label{sec:prop}
We first accelerate the SIC benchmark without changing its selection
rule, then present the geometry-based analog design and examine the
conditioning of its effective channel.
\subsection{Exact rank-$r$ reformulation of SIC}

\begin{lemma}
\label{lem:rankr}
Let $\Hb_m\in\mathbb C^{r\times N_s}$ with
$r=KN_r$ and $\mathbf W\succeq0$. Then
$\Hb_m^H\mathbf W\Hb_m$ and
$\mathbf W\Hb_m\Hb_m^H$ share the same nonzero eigenvalues.
Furthermore, for $\lambda\neq0$, if
$(\mathbf W\Hb_m\Hb_m^H)\mathbf u
=
\lambda\mathbf u,
\ 
\mathbf u\in\mathbb C^r,$ then
$\mathbf v
=
\Hb_m^H\mathbf u$ is a nonzero eigenvector of
$\Hb_m^H\mathbf W\Hb_m$
associated with the same eigenvalue $\lambda$.
Consequently, when $r\le N_s$, each SIC candidate can be evaluated in
$O(N_s r^2)$ operations instead of $O(N_s^2 r)$, while yielding
identical SIC decisions.
\end{lemma}

\begin{IEEEproof}
The matrices $\mathbf{XY}$ and $\mathbf{YX}$ share the same nonzero
eigenvalues. Setting $\mathbf X=\Hb_m^H$ and
$\mathbf Y=\mathbf W\Hb_m$ gives the eigenvalue equivalence. Moreover,
\begin{equation}
\label{eq:id}
\Hb_m^H\mathbf W\Hb_m(\Hb_m^H\mathbf u)
=
\Hb_m^H(\mathbf W\Hb_m\Hb_m^H\mathbf u)
=
\lambda\,\Hb_m^H\mathbf u ,
\end{equation}
which proves the eigenvector mapping; $\lambda\neq0$ ensures that
$\Hb_m^H\mathbf u\neq\mathbf0$.
\end{IEEEproof}

Caching $\Hb_m\Hb_m^H$ gives an overall SIC update cost of
$C_{\mathrm{rank}\text{-}r}\approx M N_s r^2+
\tfrac{M^2}{2}r^3$ cMAC, linear in $N_s$ for fixed $M$ and $r$.
At the dimensions in Table~\ref{tab:cplx}, the kernel cost falls by
about $5\times10^3$; the measured wall-clock speed-up is
$\sim9\times10^3$ for the tested implementation. This generic
reformulation is particularly useful when $N_s\gg r$ (here $729$
versus $8$), with a per-candidate reduction of roughly $N_s/r$.
It gives no asymptotic benefit at $r=N_s$, and the original form
is preferable for $r>N_s$.

\subsection{Geometric assignment with conjugate phase}

Let $u(m)\in\{1,\ldots,K\}$ denote the user assigned to satellite $m$.
For moderate loading, we use the round-robin assignment
$u(m)=((m-1)\bmod K)+1$; at full loading,
Algorithm~\ref{alg:swap} provides a conditioning-aware assignment.
Given $u(m)$, satellite $m$ constructs its analog beamformer in
closed form as
\begin{equation}\label{eq:conj}
[\fb_m]_s
=
\frac{1}{\sqrt{N_s}}
\exp\!\big(
j\frac{2\pi}{\lambda}
(
\|\mathbf p_{u(m)}-\mathbf q_{m,s}\|
-r_m^{\rm ref}
)\big),
\end{equation}
where $r_m^{\rm ref}=\|\mathbf p_{u(m)}-\mathbf q_m^{\rm ref}\|$ is the
range from user $u(m)$ to the panel reference point
$\mathbf q_m^{\rm ref}$, shared by all $N_s$ elements of satellite $m$.
Equation~\eqref{eq:conj} phase-matches the assigned user's spherical
wavefront using only intra-panel range differences; the common
per-satellite phase is absorbed into the digital precoder. Assignment
sets the analog focusing direction, not an exclusive data association:
the generally dense BD precoder \eqref{eq:bd} can convey a component
of any user's stream through any satellite port.

Equation~\eqref{eq:conj} uses orbital ephemerides and user positions,
not element-level CSI; for a given assignment, each satellite can
compute its analog weights locally without element-level CSI feedback
or iterative analog optimization. In the modeled LEO setting, residual
intra-panel phase drift is on the order of $1$\,rad/s and can be
compensated by geometry-based local phase updates.
Table~\ref{tab:ovh} compares control and acquisition loads under the
stated one-RF-chain, pilot-based estimation model. Each pilot yields
one analog observation per satellite, so estimating $\Hb$ requires
$N_s$ times as many pilots as estimating $\Gb$ (and $N_s$ times as
much CSI feedback in FDD). The considered centralized SIC implementation
also distributes $MN_s$ analog phases over ISLs, whereas the proposed
analog weights are computed locally. Geometry-predicted SIC can avoid
element-domain pilots but retains its sequential analog computation.
Both the proposed design and SIC can predict their channels between
pilots from user positions and ephemerides; position accuracy sets the
refresh interval $T_u$ of $\Gb$ and $\Fb_{\mathrm{BB}}$ (Sec.~\ref{sec:num}).

\begin{table}[t]
\caption{Acquisition and ISL control load per refresh ($M{=}61$, $N_s{=}729$,
$K{=}8$, $N_r{=}1$; one RF chain per satellite).}
\vspace{-5pt}
\label{tab:ovh}
\centering
\footnotesize
\setlength{\tabcolsep}{3pt}
\begin{tabular}{lcc}
\hline
 & Proposed & Pilot-based SIC \\
\hline
Channel estimated & $\Gb$: $KM{=}488$ & $\Hb$: $KMN_s{\approx}3.6{\times}10^5$ \\
Pilots, TDD (FDD) & $K$ ($M$) & $KN_s$ ($MN_s$) \\
$\Fb_{\mathrm{RF}}$ over ISLs & none (local) & $MN_s{\approx}4.4{\times}10^4$ phases \\
$\Fb_{\mathrm{BB}}$ over ISLs & $KM$ & $KM$ \\
Side information & positions, ephemerides & same, for prediction \\
\hline
\end{tabular}
\end{table}

\begin{proposition}
\label{prop:egt}
For a line-of-sight steering segment
$\ab=[a_1,\ldots,a_{N_s}]^T$ with constant-modulus entries,
the phase-conjugate beamformer in \eqref{eq:conj} achieves the maximum
array gain among all phase-only vectors:
\begin{equation}
\label{eq:egt}
\max_{|f_s|=1/\sqrt{N_s}}
\big|\ab^H\fb\big|
=
\frac{1}{\sqrt{N_s}}
\sum_{s=1}^{N_s}|a_s|
=
\|\ab\|_2 .
\end{equation}
The bound follows from the triangle inequality and is attained when
the beamformer phases align with those of $\ab$, up to a common phase.
\end{proposition}

Proposition~\ref{prop:egt} establishes phase-only array-gain
optimality for the assigned LoS user, not joint sum-rate optimality.
Without user diversification, composite analog beams may favor the
same dominant user at several satellites, increasing port-domain
channel correlation and weakening digital interference suppression.

In contrast, geometric assignment distributes the analog focusing
directions across users. After absorbing each port's common phase into
the digital precoder, the port-domain entries satisfy
\begin{equation}
\label{eq:entries}
\begin{aligned}
G_{u(m),m}
&=
\frac{1}{\sqrt{N_s}}
\sum_s |h_{u(m),m,s}|,\\
G_{k,m}
&=
\frac{1}{\sqrt{N_s}}
\sum_s
|h_{k,m,s}|
e^{j\Delta\psi_{k,m,s}},
\quad k\neq u(m).
\end{aligned}
\end{equation}
Here, $\Delta\psi_{k,m,s}$ denotes the residual phase mismatch.
The assigned user's contributions add coherently, while other users'
contributions retain residual phase differences. When these phases
vary sufficiently across satellite ports, assignment can improve the
conditioning of $\Gb$ and make digital interference suppression less
sensitive to channel-row alignment.

\begin{figure}[htbp]
\centering
\begin{minipage}[t]{0.65\textwidth}\centering
\includegraphics[width=\linewidth]{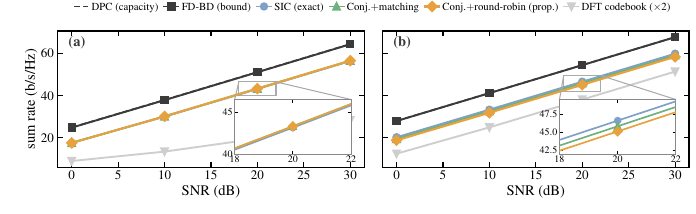}
\vspace{-6pt}
\caption{Sum rate versus SNR under the same BD$+$WF digital stage
($M{=}8$, $N_s{=}64$, $K{=}4$, $10^3$ realizations): (a) LoS;
(b) rich Saleh--Valenzuela scattering.}
\label{fig:bench}
\end{minipage}\hspace{8pt}%
\begin{minipage}[t]{0.305\textwidth}\centering
\includegraphics[width=\linewidth]{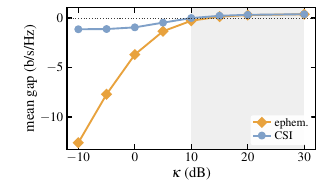}
\vspace{-6pt}
\caption{Mean gap to SIC versus Rician factor $\kappa$ ($M{=}8$,
$N_s{=}64$, $K{=}4$, $10^3$ realizations).}
\label{fig:ric}
\end{minipage}
\end{figure}

\begin{lemma}
\label{lem:cond}
Let the channel segments
$\hb_{k,m}\in\mathbb C^{N_s}$ have mutually independent
$\mathcal{CN}(0,\sigma^2)$ entries. For a fixed assignment independent
of the channels, suppose user $k$ is assigned
$\nu_k\ge \nu_{\min}\ge1$ satellites, where $\nu_{\min}=\min_k \nu_k$.
Under phase-matched beams,
$[\fb_m]_s=N_s^{-1/2}e^{-j\angle[\hb_{u(m),m}]_s}$,
the port-domain channel satisfies
$\mathbb E[|G_{k,m}|^2]=\sigma^2,
k\neq u(m),$
and
$\mathbb E[G_{u(m),m}]
=
\frac{\sqrt{\pi}}{2}
\sqrt{N_s}\,\sigma$. Thus, the ratio of unassigned to assigned
entry power scales as $(4/\pi)/N_s$. Furthermore, for any $\delta>0$,
with probability at least $1-2(M+2)e^{-c_1\delta^2}$,
\begin{equation}
\label{eq:smin}
\sigma_{\min}(\Gb)
\ge
\sqrt{\nu_{\min}}\Big(\frac{\sqrt{\pi N_s}}{2}-\delta\Big)\sigma
-
C(\sqrt K+\sqrt M+\delta)\sigma ,
\end{equation}
where $C,c_1>0$ are absolute constants. On the same event, $\Gb$ has
full row rank and
$\sigma_{\min}(\Gb)\gtrsim\sigma\sqrt{\nu_{\min}N_s}$ whenever
$N_s\ge c_0(K+M)/\nu_{\min}$, for a sufficiently large constant $c_0$
depending only on $\delta$.
\end{lemma}

\begin{IEEEproof}[Proof]
Write $\Gb=\mathbf D+\mathbf E$, where $\mathbf D$ contains the
assigned entries $G_{u(m),m}$ and is zero elsewhere. Its rows have
disjoint supports, giving
$\sigma_{\min}(\mathbf D)\ge\sqrt{\nu_{\min}}\min_m G_{u(m),m}$.
Each $G_{u(m),m}$ in \eqref{eq:entries} is a normalized sum of
$N_s$ i.i.d.\ sub-Gaussian terms. Hoeffding's inequality
\cite[Sec.~2.6]{vershynin2018} and a union bound over $m$ therefore give
$\min_m G_{u(m),m}\ge(\frac{\sqrt{\pi N_s}}{2}-\delta)\sigma$
with probability at least $1-2Me^{-c_1\delta^2}$.
By independence and circular symmetry of the Gaussian channels,
$\mathbf E$ is independent of $\mathbf D$ and has independent
$\mathcal{CN}(0,\sigma^2)$ entries outside the assigned positions,
with zeros elsewhere. Hence,
$\|\mathbf E\|_2\le C(\sqrt K+\sqrt M+\delta)\sigma$
with probability at least $1-4e^{-c_1\delta^2}$
\cite[Sec.~4.4]{vershynin2018}. Weyl's inequality and a union bound
then yield \eqref{eq:smin}.
\end{IEEEproof}

\begin{remark}
\label{rem:orb}
The LoS focusing rule in \eqref{eq:conj} has the same phase-matched
form as in Lemma~\ref{lem:cond}, but the lemma assumes independent
Gaussian channels. Its two moment predictions agree with $10^3$
Monte Carlo estimates to within $0.1\%$ for
$(M,N_s,K)=(8,64,4)$ and $(61,729,8)$. For angularly separated LoS
users, the observed off-to-assigned power ratio is within $3\%$ of
$1/N_s$, showing the same order of scaling. These observations do not
establish the lemma's bound for deterministic orbital clusters, where
users share a panel footprint and off-assignment coupling can remain
appreciable. In the tested orbital geometries, $\Gb$ is favorably
conditioned when user separations exceed the focal scale
$\lambda R_{\mathrm{s}}/D$ (where $R_{\mathrm{s}}$ is the slant range)
and $M>K$. At full loading ($M=K$), the surplus-port margin vanishes.
\end{remark}

SIC whitening discourages repeatedly selecting the same channel
directions. Geometric assignment encourages user diversification
without sequential whitening updates, although the two mechanisms
are not equivalent.

At full loading ($M=K$), BD has no surplus ports, so a small
$\sigma_{\min}(\Gb)$ can degrade the rate. Algorithm~\ref{alg:swap}
therefore improves $\sigma_{\min}(\Gb)$ through assignment swaps;
it does not directly optimize the sum rate or condition number.
For assignment $u$, let
$\Gb(u)=[\mathbf c_{1,u(1)},\ldots,\mathbf c_{M,u(M)}]$, where
$\mathbf c_{m,k}=\Hb_m\fb_{m,k}$ and $\fb_{m,k}$ follows
\eqref{eq:conj}. Candidate columns are predicted from LoS geometry
or obtained by sweeping $K$ beams per satellite ($K^2M$ coefficients).
Swaps preserve each user's satellite count. Each candidate swap uses
one SVD of the $K\times M$ effective channel, costing $O(K^2M)$;
a sweep examines $M(M-1)/2$ pairs. Strict improvement over a finite
assignment set ensures termination at a swap-local optimum, without
a claimed polynomial sweep bound. For $M=K=8$, the algorithm needed
at most $6$ sweeps ($3.1$ on average) over $10^3$ realizations,
requiring at most $1+6\cdot28=169$ SVDs versus $8!=40320$
assignments in exhaustive search.

\begin{algorithm}[t]
\caption{Conditioning-aware assignment (swap-greedy)}
\label{alg:swap}
\KwIn{$\mathbf c_{m,k}$, $m=1,\ldots,M$, $k=1,\ldots,K$}
\KwOut{$u$; $\Fb_{\mathrm{RF}}=\mathrm{blkdiag}(\fb_{1,u(1)},\ldots,\fb_{M,u(M)})$}
$u(m)\leftarrow((m-1)\bmod K)+1$, $\forall m$;
$s^\star\leftarrow\sigma_{\min}(\Gb(u))$\;
\Repeat{no swap is accepted during a complete sweep}{
  \ForEach{pair $1\le m<m'\le M$ in lexicographic order}{
    $u'\leftarrow u$ with $u'(m)$ and $u'(m')$ exchanged\;
    $s'\leftarrow\sigma_{\min}(\Gb(u'))$\;
    \lIf{$s'>s^\star$}{$u\leftarrow u'$, $s^\star\leftarrow s'$}
  }
}
\end{algorithm}

\section{Numerical Results}\label{sec:num}
All analog schemes use the same BD and water-filling procedure, with digital precoders recomputed for their respective effective channels ($10^3$ Monte-Carlo runs). Generic channels use $(M,N_s,K)=(8,64,4)$. Orbital simulations consider a $2$-GHz, $630$-km-altitude formation with $D=300$ km, $27\times27$-element panels, and ground users in a disk of radius $\rho=10$~km with $100$-m minimum separation, at $30$ dB SNR. Rate gaps expressed in dB are high-SNR SNR-equivalent values, computed as $\Delta R/[K\log_2(10)/10]$.

\emph{Channel regimes.}
Fig.~\ref{fig:bench} shows that, in pure LoS, the proposed design and gain-based matching~\cite{zhao2024} approach SIC within $0.3$ b/s/Hz, whereas DFT-codebook focusing suffers a much larger loss. In pure LoS, the dominant-singular-vector phase of~\cite{zhao2024} equals \eqref{eq:conj} up to a common phase. The two designs therefore differ mainly in their CSI requirements and assignment rules. Finite-resolution phase shifters follow the predicted array-gain loss $\mathcal{L}_B=-20\log_{10}(\sin\Delta/\Delta)$, where $\Delta=\pi 2^{-B}$. In rich Saleh--Valenzuela scattering, SIC retains a $1.1$-dB advantage because geometry alone cannot capture multipath. The Rician sweep in Fig.~\ref{fig:ric} confirms that geometry-based focusing approaches SIC as the LoS component dominates, with a gap below $0.3$ b/s/Hz for $\kappa\ge10$ dB.

\begin{figure}[htbp]
\centering
\begin{minipage}[t]{0.65\textwidth}\centering
\includegraphics[width=\linewidth]{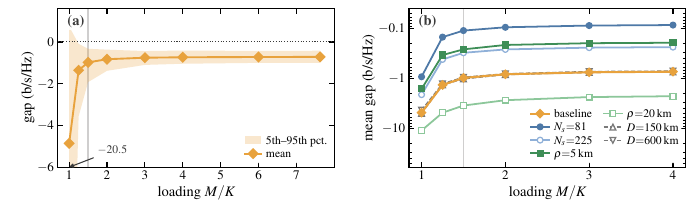}
\vspace{-6pt}
\caption{Gap $R_{\mathrm{conj}}{-}R_{\mathrm{SIC}}$ versus loading in
orbital geometry ($K{=}8$, $10^3$ realizations): (a) baseline mean and
5th--95th percentiles; (b) mean with one parameter varied at a time.}
\label{fig:orb}
\end{minipage}\hspace{8pt}%
\begin{minipage}[t]{0.33\textwidth}\centering
\includegraphics[width=\linewidth]{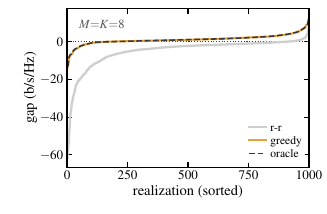}
\vspace{-6pt}
\caption{Sorted gap to SIC at $M{=}K{=}8$ ($10^3$ realizations).
Greedy: Algorithm~\ref{alg:swap}; oracle: maximum $\sigma_{\min}(\Gb)$
over all $8!$ assignments.}
\label{fig:assign}
\end{minipage}
\end{figure}

\emph{Loading and conditioning.}
Fig.~\ref{fig:orb}(a) reveals a clear loading dependence. The proposed design approaches SIC within $0.31$ dB for $M/K\ge2$, but its performance deteriorates near full loading. The transition around $M/K\approx1.5$ persists across the geometry sweeps in Fig.~\ref{fig:orb}(b), although it remains an empirical observation. This behavior is consistent with Remark~\ref{rem:orb}: spare satellite ports improve effective-channel conditioning, while overlapping panel footprints limit user separation. The along-baseline focal scale $\lambda R_{\mathrm{s}}/D$ is submeter in the tested geometries. When $M<K$, conventional BD cannot support all independent user streams simultaneously, motivating scheduling or alternative multiuser transmission schemes.

\begin{figure}[htbp]
\centering
\includegraphics[width=\textwidth]{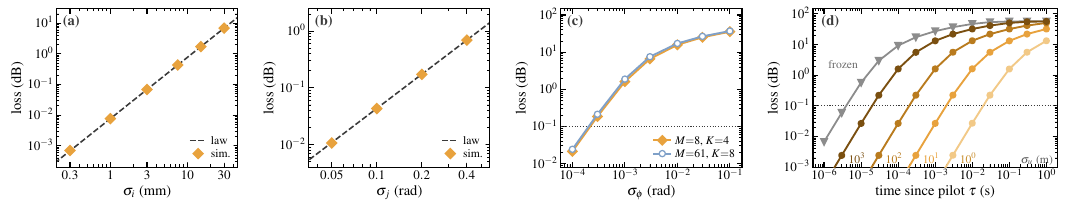}
\vspace{-6pt}
\caption{Error budget ($M{=}8$, $K{=}4$, $10^3$ realizations):
(a) $\sigma_i$ and (b) $\sigma_j$ compared with \eqref{eq:loss_new};
(c) phase drift $\sigma_\phi$, also for $M{=}61$, $K{=}8$;
(d) age $\tau$ of $\Fb_{\mathrm{BB}}$, either frozen (gray) or
recomputed from $\Gb$ predicted with user-position error $\sigma_u$ (m).}
\label{fig:rob}
\end{figure}
\emph{Full-loading assignment.}
At $M=K$, round-robin assignment can produce poorly conditioned effective channels. Algorithm~\ref{alg:swap} increases the 5th-percentile minimum singular value from $1.98$ to $4.80$ and improves the mean rate gap relative to SIC from $-4.86$ to $+1.22$ b/s/Hz. The 5th-percentile rate gap also improves from $-20.5$ to $-2.70$ b/s/Hz (Fig.~\ref{fig:assign}). These gains arise from improved port separation rather than stronger individual beams. A positive gap relative to SIC is possible because SIC is a sequential heuristic, not a globally optimal sum-rate design. Multi-antenna receiver experiments show similarly small gaps to SIC (mean $-0.31$ and $-0.44$~b/s/Hz for $(M,K,N_r)=(8,4,2)$ and $(61,8,2)$).

\emph{Panel and position errors.}
Independent element-position error $\sigma_i$ and phase jitter $\sigma_j$ induce coherent array-gain losses:
\begin{equation}\label{eq:loss_new}
\mathcal{L}(\sigma_i) = 10\log_{10}e\,(2\pi\sigma_i/\lambda)^2,\quad
\mathcal{L}(\sigma_j) = 10\log_{10}e\,\sigma_j^2,
\end{equation}
consistent with Fig.~\ref{fig:rob}(a), (b). In the tested single-snapshot protocol, re-estimating the effective channel largely mitigates rigid satellite-position offsets up to $100$~m and user-position offsets of $1$~km (loss ${\le}10^{-4}$~dB and ${\approx}0.01$~dB, respectively). This does not imply immunity to stale geometry information.

\emph{Distributed coherence.}
Quasi-static inter-satellite phase offsets are captured by pilot-based effective-channel estimation, whereas a residual carrier-frequency offset $\Delta f$ causes a phase drift of $2\pi\Delta f\tau$ between pilots and data separated by $\tau$. At the high post-beamforming SNR, a drift of only $\sigma_\phi=2.2\times10^{-4}$ rad ($\Delta f\approx0.035$~Hz at $\tau=1$~ms) causes a $0.1$-dB loss [Fig.~\ref{fig:rob}(c)]. The other results assume a formation-wide frequency reference, or phase tracking, that meets this budget. Channel ageing is similarly critical: a frozen digital precoder reaches this loss within $4\,\mu$s under orbital motion. Ephemeris-aided prediction extends the tolerable update interval, with $T_u\approx20\,\mathrm{ms}(1\,\mathrm{m}/\sigma_u)$ for the same loss threshold [Fig.~\ref{fig:rob}(d)]; $T_u$ covers the pilot interval plus processing and ISL latency.

\emph{ISL impairments.}
Digital-precoder quantization to $12$ bits per real dimension incurs only $0.21$ dB loss. When each port misses an update with probability $2\%$, the mean loss is $7.0$~dB if the missed ports go silent unnoticed and $0.19$~dB if BD is recomputed over the acknowledged ports. Beam squint is negligible for frequency offsets up to $5\%$ of the carrier, while differential propagation delay is compensated through timing advance.

\section{Conclusion}

This letter investigated geometry-based analog beamforming for distributed satellite formations as a low-complexity alternative to successive interference cancellation (SIC). By combining satellite--user assignment with closed-form spherical-wave focusing, the proposed design avoids element-level CSI acquisition and iterative optimization at the analog stage. Under identical digital processing, it achieves an average SNR-equivalent loss of at most $0.31$\,dB relative to SIC in the evaluated orbital line-of-sight scenarios with at least two satellite ports per user. Our analysis and simulations identify port-domain conditioning as a key factor behind this performance, while conditioning-aware assignment substantially improves the results at full loading. An exact low-rank reformulation further reduces the computational burden of the SIC benchmark without changing its decisions.

The robustness results reveal that geometric focusing tolerates position errors when the effective channel is re-estimated, but coherent distributed transmission remains highly sensitive to inter-satellite phase drift and channel ageing. These findings highlight the importance of accurate synchronization, geometry prediction, and timely digital-precoder updates. Future work will address deterministic orbital-channel conditioning, wideband true-time-delay beamforming, and formation-wide frequency synchronization.

\bibliographystyle{IEEEtran}
\bibliography{ref}

\end{document}